\documentclass[11pt]{article}
\usepackage[margin= 1in]{geometry}
\IfFileExists{lmodern.sty}{\usepackage[T1]{fontenc}\usepackage{lmodern}}{}
\usepackage{amsmath,amssymb,amsthm,mathtools}
\usepackage{microtype}
\usepackage{enumitem}
\usepackage{titlesec}
\usepackage[colorlinks=true,urlcolor=blue,linkcolor=blue]{hyperref}

\titleformat{\section}{\large\bfseries}{\thesection.}{0.5em}{}
\titlespacing*{\section}{0pt}{9pt plus 2pt}{3pt}
\setlist{itemsep=1pt,topsep=2pt,parsep=0pt}

\titlespacing*{\paragraph}{0pt}{5pt plus 1pt}{0.5em}
\hypersetup{citecolor=blue,pdftitle={A Simple Walk for Matrix Spencer},pdfauthor={Nikhil Bansal}}

\newtheorem{theorem}{Theorem}
\newtheorem{proposition}[theorem]{Proposition}
\newtheorem{lemma}[theorem]{Lemma}

\newcommand{\R}{\mathbb R}
\newcommand{\tr}{\operatorname{tr}}
\newcommand{\poly}{\operatorname{poly}}
\newcommand{\norm}[1]{\lVert #1\rVert}
\newcommand{\ip}[1]{\langle #1\rangle}
\newcommand{\arxiv}[1]{\href{https://arxiv.org/abs/#1}{arXiv:#1}}

\title{A Simple Walk for Matrix Spencer}
\author{Nikhil Bansal\thanks{University of Michigan. Email: bansaln@umich.edu. Supported in part by NSF award CCF-2504995.}}
\date{}

\begin{document}
\maketitle

\begin{abstract}
\noindent We present a simple polynomial-time algorithm for the Matrix Spencer problem, found by Astra 6.3 and communicated
here by the author. Given symmetric matrices $A_1,\dots,A_n\in\R^{d\times d}$ with $\norm{A_i}\le1$, it finds signs $y_i\in\{\pm1\}$ such
that $\norm{\sum_iy_iA_i}=O(\sqrt{n\log(2+d/n)})$. The algorithm is a walk on fractional colorings, and its analysis only uses basic calculus and
linear algebra.
\end{abstract}

\section{Introduction}

In a classical result, Spencer~\cite{Spe85} showed that for any vectors $a_1,\dots,a_n\in[-1,1]^d$, there are signs $y_i\in\{\pm1\}$ with
discrepancy $\norm{\sum_iy_ia_i}_\infty=O(\sqrt{n\log(2+d/n)})$. In particular, this is $O(\sqrt n)$ for $d=n$, while random
signs only give $O(\sqrt{n\log n})$.

The Matrix Spencer conjecture~\cite{Zou12,Mek14} asks if this also holds for matrices, i.e., whether
for any symmetric matrices $A_1,\dots,A_n\in\R^{d\times d}$ with $\norm{A_i}\le1$, there are signs $y_i\in\{\pm1\}$ such that
$\norm{\sum_iy_iA_i}=O(\sqrt{n\log(2+d/n)})$. Here $\norm\cdot$ denotes the operator norm for matrices, and the Euclidean
norm for vectors. Spencer's result corresponds to diagonal matrices.

After various partial results, see e.g.~\cite{HRS22,DJR22,BJM23}, this was recently resolved for $d=n$ by Akbas and
Sra~\cite{AS26}, using matrix small-ball estimates and matrix-weighted Poincar\'e inequalities. See also~\cite{BK26} for a simpler proof
based on a matrix Brascamp--Lieb inequality, and~\cite{SZ26} for a better constant and a faster algorithm. For $d\ge n$,
Kathuria~\cite{Kat26} improved the dependence on $d/n$ in~\cite{AS26}, and obtained the bound above. His algorithm is based on ideas from free
probability, and uses a potential that combines Lehner's formula with Tsallis regularization, defined as the optimum value of a semidefinite
program.

In this note, we present a simple algorithm that achieves this bound, based on an explicit potential.
The proof is elementary and self-contained, and only uses basic calculus and linear algebra.

\begin{theorem}\label{thm:main}
Let $A_1,\dots,A_n\in\R^{d\times d}$ be symmetric matrices with $\norm{A_i}\le1$. Then, in deterministic polynomial time, we can find signs
$y_1,\dots,y_n\in\{\pm1\}$ such that $\norm{\sum_{i=1}^ny_iA_i}=O\bigl(\sqrt{n\log(2+d/n)}\bigr)$.
\end{theorem}

By the standard partial coloring approach~\cite{Spe85,LM15}, it suffices to show the following.

\begin{proposition}\label{prop:partial}
Let $A_1,\dots,A_n$ be as in Theorem~\ref{thm:main}, and let $x^0\in[-1,1]^n$. Then, we can find
$x\in[-1,1]^n$ with at least $n/2$ coordinates in $\{\pm1\}$, such that
$\|\sum_{i=1}^n(x_i-x^0_i)A_i\|=O\bigl(\sqrt{n\log(2+d/n)}\bigr).$
\end{proposition}

To get Theorem~\ref{thm:main}, we start with $x^0=0$, and repeatedly apply Proposition~\ref{prop:partial} to the coordinates that are not in
$\{\pm1\}$ yet. After $j$ rounds, there are at most $2^{-j}n$ such coordinates. So, as $n\log(2+d/n)$ is increasing in $n$, the total
discrepancy is at most
\[
  \sum_{j\ge0}O\Bigl(\sqrt{2^{-j}n\,\log(2+2^jd/n)}\Bigr)=O\bigl(\sqrt{n\log(2+d/n)}\bigr) .
\]

\section{High-level idea}

We now describe the idea for Proposition~\ref{prop:partial}, where for simplicity we assume that $x^0=0$. Let us scale the $A_i$ by
$1/\sqrt n$, so that $\sum_iA_i^2\preceq I$, where $\preceq$ denotes the L\"owner order. By replacing $A_i$ by the block-diagonal matrix
$\operatorname{diag}(A_i,-A_i)$, it then suffices to bound the largest eigenvalue of $\sum_ix_iA_i$. So for $p=O(\log(2+d/n))$, we want that
$\alpha\sum_ix_iA_i\preceq5I$ for some $\alpha=\Omega(1/\sqrt p)$.

We start with the fractional coloring $x=0$, and move $x$ gradually in $[-1,1]^n$ until at least half the coordinates reach $\pm1$, while
keeping $\alpha\sum_ix_iA_i$ below the \emph{barrier} $5I$. To avoid getting stuck near the barrier, we also maintain a \emph{budget}, which
is a matrix $B\succeq0$, to pay for the future moves of $x$, and ensure that at all times
\begin{equation}\label{eq:gapidea}
  Z:=5I-\alpha\sum_ix_iA_i-B\succ0 .
\end{equation}

\paragraph{The budget.}
For a vector $v\in\R^n$, let $A_v:=\sum_iv_iA_i$. To see how large $B$ should be, suppose we perturb $x$ by $\pm\delta v$ with equal
probability, for some unit vector $v$, and decrease $B$ by $\Delta B=O(\delta^2)$. Ignoring lower-order terms, the expected change in
$Z^{-1}$ is
\begin{equation}\label{eq:change}
  Z^{-1}\bigl(\alpha^2\delta^2A_vZ^{-1}A_v-\Delta B\bigr)Z^{-1} .
\end{equation}
So to ensure that $Z^{-1}$ does not increase in expectation, we need that $\Delta B\succeq\alpha^2\delta^2A_vZ^{-1}A_v$. In
particular, if we only perturb $x_i$, we need that $\Delta B\succeq\alpha^2\delta^2A_iZ^{-1}A_i$. As $x_i\in[-1,1]$, its total
variance is at most $1$. This motivates defining the \emph{cost} as
\begin{equation}\label{eq:costidea}
  C:=\sum_iA_iZ^{-1}A_i .
\end{equation}
That is, if the cost stayed fixed and we only moved one coordinate at a time, then a budget of $\alpha^2C$ would suffice.
Note that $C=\sum_jA_{u_j}Z^{-1}A_{u_j}$ for any orthonormal basis $u_1,\dots,u_n$ of $\R^n$, as $A_v$ is linear in $v$ and
$\sum_ju_ju_j^\top=I$.

\paragraph{The potential.}
However, the cost can increase as we move. So the key idea is to let $B$ evolve as a separate variable, and to only require that the
\emph{slack}
\begin{equation}\label{eq:slackidea}
  S:=B-C-(1-\norm x^2/n)I
\end{equation}
satisfies $S\succ0$. Here we ask $B$ to be larger than $C$ instead of $\alpha^2C$, which leaves a lot of room for the cost to
change. The last term gives some extra slack at each step, as $\norm x^2$ increases.

To keep $S\succ0$, we use the potential
\begin{equation}\label{eq:potidea}
  \Phi:=\tr S^{-p},
\end{equation}
which blows up if some eigenvalue of $S$ approaches $0$. We show that there is always a move that decreases $\Phi$, unless some direction
$v$ is too costly.

\paragraph{Dropping directions.}
If some direction $v$ is too costly, we simply do not move along $v$ any more, and drop it from the sum in~\eqref{eq:costidea}. This is similar to the walk
of Lovett and Meka~\cite{LM15}, which only moves orthogonally to the tight constraints; see also~\cite{Kat26}. Dropping
$v$ decreases $C$, and hence also $\Phi$, and we show that $\Phi$ decreases by $\Omega(1)$ each time. Initially, we set $B=4I$, so that
$S\succeq2I$ and $\Phi\le2d\cdot2^{-p}$. So for a suitable $p=O(\log(2+d/n))$, we drop at most $n/8$ directions. This is fine as we only need
that half the coordinates reach $\pm1$.

\section{The algorithm}

We now prove Proposition~\ref{prop:partial}. We assume that $n\ge24$. As
above, we replace each $A_i$ by $\operatorname{diag}(A_i,-A_i)/\sqrt n$. So the $A_i$ are now $2d\times2d$ matrices with
$\sum_iA_i^2\preceq I$. Let $p\ge2$ be the smallest integer such that $2^p\ge256\,d/n$, and let $\alpha:=1/(60\sqrt p)$.

We maintain $x\in[-1,1]^n$, a symmetric matrix $B$, and a subspace $V\subseteq\R^n$ of directions along which we can still move. As
in~\eqref{eq:gapidea}, let
\begin{equation}\label{eq:gap}
  Z:=5I-\alpha\sum_i(x_i-x^0_i)A_i-B\qquad\text{and}\qquad G:=Z^{-1} .
\end{equation}
For a symmetric matrix $X$, let
\[
  \Gamma(X):=\sum_{j=1}^kA_{u_j}XA_{u_j},
\]
where $u_1,\dots,u_k$ is an orthonormal basis of $V$. As before, $\Gamma(X)$ does not depend on the choice of the basis. The cost is now
$\Gamma(G)$, which is the same as~\eqref{eq:costidea} for $V=\R^n$. As in~\eqref{eq:slackidea} and~\eqref{eq:potidea}, we define the slack and the potential as
\begin{equation}\label{eq:slack}
  S:=B-\Gamma(G)-(1-\norm x^2/n)I\qquad\text{and}\qquad\Phi:=\tr S^{-p} .
\end{equation}
We also write $W:=S^{-p-1}$.

Initially, we set $x=x^0$, $B=4I$ and $V=\R^n$. We maintain that $Z\succ0$ and $S\succ0$. Whenever $x_i\in\{\pm1\}$, we \emph{freeze} $i$,
i.e., we do not update $x_i$ any more, and restrict $V$ to the vectors with $v_i=0$. We repeat the following until at least $n/2$
coordinates are frozen.

\paragraph{Dropping a direction.}
If there is a unit vector $v\in V$ such that $\tr(WA_vGA_v)>1$, we replace $V$ by $V\cap v^\perp$. Note that
$p\tr(WA_vGA_v)$ is the first-order decrease in $\Phi$ when we drop $v$.

\paragraph{A step of the walk.}
Otherwise, we pick a unit vector $v\in V$, and move $x$ and $B$ as
\begin{equation}\label{eq:motion}
  x(t)=x+tv\qquad\text{and}\qquad B(t)=B-16p\,\alpha^2t^2A_vGA_v,
\end{equation}
for time $\delta=1/\poly(n,d)$, where $x$, $B$ and $G$ on the right are the values at the start of the step.\footnote{By~\eqref{eq:change},
decreasing $B$ by $\alpha^2t^2A_vGA_v$ suffices to pay for a move of $tv$. To see why we decrease it by $16p$ times more, suppose that $S$ is a
scalar. Then $\ddot\Phi=pS^{-p-1}\bigl((p+1)\dot S^2/S-\ddot S\bigr)$, so to have $\ddot\Phi<0$, we need $\ddot S$ to be about $p$ times
larger than $\dot S^2/S$. Decreasing $B$ further achieves this, as it increases $Z$, and hence decreases the cost $\Gamma(Z^{-1})$.} We stop the step earlier if some
coordinate needs to be frozen. Unless stated otherwise, dots denote derivatives with respect to $t$ at the start of the step, with $V$ fixed.

The vector $v$ is given by the following proposition, which is the main step in the proof.
\begin{proposition}\label{prop:direction}
Suppose that $Z\succ0$, $S\succ0$, $\tr G\le2d$, $\dim V\ge3n/8$, and that no direction needs to be dropped. Then, in polynomial time, we can
find a unit vector $v\in V$ such that
\[
  \ip{x,v}=0,\qquad\tr\dot G=0,\qquad\dot\Phi=0,\qquad\text{and}\qquad\ddot\Phi\le-(p/n)\tr W .
\]
\end{proposition}
So for $\delta$ small enough, $\Phi$ decreases in each step, which keeps $S\succ0$. As $\ip{x,v}=0$, each step
of length $\delta$ increases $\norm x^2$ by $\delta^2$. This cannot continue forever, as $\norm x^2\le n$, and so at least $n/2$ coordinates
are eventually frozen.

\section{The analysis}

\paragraph{Initialization.}
Initially, we have $Z=G=I$ and $\Gamma(G)=\sum_iA_i^2\preceq I$. So $S\succeq4I-I-I=2I$, and hence $\Phi\le2d\cdot2^{-p}\le n/128$. Moreover,
$\tr G=2d$. We will show that $\Phi$ and $\tr G$ never increase.

\paragraph{The final bound.}
As $S\succ0$, we have $B\succ0$, and as $Z\succ0$, this gives that $\alpha\sum_i(x_i-x^0_i)A_i\prec5I$. As the $A_i$ are of the form
$\operatorname{diag}(A,-A)$, we get that $\alpha\norm{\sum_i(x_i-x^0_i)A_i}<5$. For the original matrices, this is a bound of
$5\sqrt n/\alpha=300\sqrt{pn}$, which proves Proposition~\ref{prop:partial} as $p=O(\log(2+d/n))$.

This also gives that $Z+B\preceq10I$, and hence
\begin{equation}\label{eq:bounds}
  \Gamma(G)\preceq B\preceq10I\qquad\text{and}\qquad S\preceq B\preceq10I .
\end{equation}

\paragraph{Dropping directions.}
Restricting $V$ to a smaller subspace can only decrease $\Gamma(G)$, which increases $S$ and decreases $\Phi$.
\begin{lemma}\label{lem:drop}
Whenever we drop a direction, $\Phi$ decreases by at least $1/12$.
\end{lemma}
\begin{proof}
Let $v$ be the direction that we drop, and let $E:=A_vGA_v$. Then $S$ changes to $S+E$. Let $M:=S^{-1}$ and $N:=(S+E)^{-1}$, so that
$N\preceq M$. We first show that $\tr N^p\le\tr(M^{p-1}N)$. In an eigenbasis of $N$, we have $N_{ii}\le M_{ii}$, and by convexity
$(M_{ii})^{p-1}\le(M^{p-1})_{ii}$. So $\tr N^p=\sum_iN_{ii}^p\le\sum_i(M^{p-1})_{ii}N_{ii}=\tr(M^{p-1}N)$, as claimed.

As $M-N=ME^{1/2}(I+E^{1/2}ME^{1/2})^{-1}E^{1/2}M$, and $W=M^{p+1}$, $\Phi$ decreases by at least
\[
  \tr\bigl(M^{p-1}(M-N)\bigr)=\tr\bigl(E^{1/2}WE^{1/2}(I+E^{1/2}ME^{1/2})^{-1}\bigr)\ge\frac{\tr(WE)}{1+\norm{E^{1/2}ME^{1/2}}} .
\]
As $z\le1+z^{p+1}$ for $z\ge0$, we have $M\preceq I+W$. As $v$ is a unit vector in $V$, we have $E\preceq\Gamma(G)\preceq10I$
by~\eqref{eq:bounds}. So $\norm{E^{1/2}ME^{1/2}}\le10+\tr(WE)$, and the right side is at least $1/12$ as $\tr(WE)>1$.
\end{proof}
As $\Phi\le n/128$ initially, Lemma~\ref{lem:drop} gives that we drop at most $12n/128<n/8$ directions. If fewer than $n/2$
coordinates are frozen, we have $\dim V\ge n-n/2-n/8=3n/8$, as needed in Proposition~\ref{prop:direction}.

\paragraph{Proof of Proposition~\ref{prop:direction}.}
The next lemma bounds $\ddot\Phi$.
\begin{lemma}\label{lem:second}
For all unit vectors $v\in V$ with $\ip{x,v}=0$, we have
\begin{equation}\label{eq:second}
  \ddot\Phi\le- (2p/n) \tr W+32p^2\,\alpha^2\tr(WA_vGA_v)+p(p+1)2^{-p}\tr(W\dot SW\dot S) .
\end{equation}
\end{lemma}
The next lemma shows that the last two terms can be made small.
\begin{lemma}\label{lem:average}
Under the assumptions of Proposition~\ref{prop:direction}, we can find, in polynomial time, a unit vector $v\in V$ with
$\ip{x,v}=0$, $\tr\dot G=0$ and $\dot\Phi=0$, such that
\begin{equation}\label{eq:average}
  32p\,\alpha^2\tr(WA_vGA_v)+(p+1)2^{-p}\tr(W\dot SW\dot S)\le(1/n)\tr W .
\end{equation}
\end{lemma}
Adding~\eqref{eq:second} and~\eqref{eq:average} gives that $\ddot\Phi\le-(p/n)\tr W$, which proves Proposition~\ref{prop:direction}.

\begin{proof}[Proof of Lemma~\ref{lem:second}]
By~\eqref{eq:gap} and~\eqref{eq:motion}, $\dot Z=-\alpha A_v$ and $\ddot Z=32p\,\alpha^2A_vGA_v$. As $G=Z^{-1}$, we have
\[
  \dot G=\alpha GA_vG\qquad\text{and}\qquad\ddot G=2G\dot ZG\dot ZG-G\ddot ZG=-(32p-2)\,\dot GZ\dot G .
\]
As $\ip{x,v}=0$ and $\norm v=1$, the first two derivatives of $\norm x^2$ are $0$ and $2$. So by~\eqref{eq:slack},
\begin{equation}\label{eq:Sdots}
  \dot S=-\Gamma(\dot G)\qquad\text{and}\qquad\ddot S=(2/n)I-32p\,\alpha^2A_vGA_v+(32p-2)\,\Gamma(\dot GZ\dot G) .
\end{equation}
As $\Phi=\tr S^{-p}$, we have $\dot\Phi=-p\tr(W\dot S)$, and differentiating once more,
\[
  \ddot\Phi/p=-\tr(W\ddot S)+\sum_{r=1}^{p+1}\tr\bigl(S^{-r}\dot SS^{-(p+2-r)}\dot S\bigr)\le-\tr(W\ddot S)+(p+1)\tr(W\dot SS^{-1}\dot S) .
\]
Here, each term in the sum is at most $\tr(W\dot SS^{-1}\dot S)$. Indeed, writing these traces in an eigenbasis of $S$ with eigenvalues
$s_a$, this follows as $s_a^{-r}s_b^{-(p+2-r)}+s_b^{-r}s_a^{-(p+2-r)}\le s_a^{-p-1}s_b^{-1}+s_b^{-p-1}s_a^{-1}$ for
$1\le r\le p+1$, by weighted AM--GM.
As $z\le2+2^{-p}z^{p+1}$ for $z\ge0$, we have $S^{-1}\preceq2I+2^{-p}W$, and hence
\[
  (p+1)\tr(W\dot SS^{-1}\dot S)\le2(p+1)\tr(W\dot S^2)+(p+1)2^{-p}\tr(W\dot SW\dot S) .
\]
So by~\eqref{eq:Sdots}, it suffices to show that $2(p+1)\dot S^2\preceq(32p-2)\,\Gamma(\dot GZ\dot G)$.

Let $R$ and $T$ be the matrices obtained by stacking the matrices $G^{1/2}A_{u_j}$ and $G^{-1/2}\dot GA_{u_j}$, for $j=1,\dots,k$, on top of
each other. Then $\dot S=-R^\top T$, $\Gamma(G)=R^\top R$ and $\Gamma(\dot GZ\dot G)=T^\top T$. As $\Gamma(G)\preceq10I$
by~\eqref{eq:bounds}, we have $RR^\top\preceq10I$. So $\dot S^2=T^\top RR^\top T\preceq10\,\Gamma(\dot GZ\dot G)$, and the claim follows as
$20(p+1)\le32p-2$ for $p\ge2$.
\end{proof}

\begin{proof}[Proof of Lemma~\ref{lem:average}]
We find a subspace $U\subseteq V$ of dimension at least $n/8$, and show that~\eqref{eq:average} holds on average over some orthonormal basis of
$U$.

For $v\in V$, let $K_v:=2^{-p/2}G^{1/2}A_vG^{1/2}$. Then the squared Frobenius norm $\norm{K_v}_F^2$ is a quadratic form on $V$, with trace
\[
\sum_{j=1}^k\norm{K_{u_j}}_F^2=2^{-p}\tr\bigl(G\,\Gamma(G)\bigr)\le2^{-p}\cdot10\tr G\le20d\cdot2^{-p}\le n/12 .
\]
So at most $n/12$ of its eigenvalues are larger than $1$. Moreover, $\ip{x,v}$, $\tr\dot G$ and $\dot\Phi$ are linear in $v$. So there is a
subspace $U\subseteq V$ of dimension at least $3n/8-n/12-3\ge n/8$ on which these are all $0$, and $\norm{K_v}_F\le\norm v$. Let
$v_1,\dots,v_\ell$ be an orthonormal basis of $U$ that diagonalizes the quadratic form $\norm{K_v}_F^2$ on $U$. Then the matrices $K_{v_i}$
are pairwise orthogonal, and $\norm{K_{v_i}}_F\le1$.

\emph{The first term.} Let $L_j:=W^{1/2}A_{u_j}G^{1/2}$, and let $H$ be the $k\times k$ matrix with entries $H_{ij}=\tr(L_i^\top L_j)$. Then
$H\succeq0$, and it is the matrix of the quadratic form $\tr(WA_vGA_v)$ on $V$ in the basis $u_1,\dots,u_k$. As no direction needs to be
dropped, we have $H\preceq I$. By~\eqref{eq:bounds}, also $\tr H=\tr(W\,\Gamma(G))\le10\tr W$. So
\begin{equation}\label{eq:first}
\sum_{i=1}^\ell\tr(WA_{v_i}GA_{v_i})\le\tr H\le10\tr W .
\end{equation}
\emph{The second term.} For a $2d\times2d$ matrix $X$, let $\mathcal L(X):=\sum_jL_jXL_j^\top$. As
$\dot S=-\alpha\,\Gamma(GA_vG)$ by~\eqref{eq:Sdots}, we have $2^{-p/2}W^{1/2}\dot SW^{1/2}=-\alpha\,\mathcal L(K_v)$, and hence
$2^{-p}\tr(W\dot SW\dot S)=\alpha^2\norm{\mathcal L(K_v)}_F^2$. As the $K_{v_i}$ are pairwise orthogonal and $\norm{K_{v_i}}_F\le1$, the sum
of $\norm{\mathcal L(K_{v_i})}_F^2$ is at most the sum of $\norm{\mathcal L(X)}_F^2$ over any orthonormal basis of the space of
$2d\times2d$ matrices. Using the basis $e_ae_b^\top$, this gives
\begin{equation}\label{eq:quartic}
  \sum_{i=1}^\ell\norm{\mathcal L(K_{v_i})}_F^2\le\sum_{a,b}\Bigl\lVert\sum_j(L_je_a)(L_je_b)^\top\Bigr\rVert_F^2=\sum_{i,j}\tr(L_i^\top L_j)^2=\tr H^2\le\tr H\le10\tr W ,
\end{equation}
where we used that $0\preceq H\preceq I$.

By~\eqref{eq:first} and~\eqref{eq:quartic}, and as $\ell\ge n/8$ and $\alpha^2=1/(3600p)$, the average of the left hand side
of~\eqref{eq:average} over $v_1,\dots,v_\ell$ is at most
\[
  \frac1\ell\bigl(32p\,\alpha^2+(p+1)\alpha^2\bigr)\cdot10\tr W\le\frac{80(33p+1)}{3600p}\cdot\frac1n\tr W\le\frac1n\tr W .
\]
So~\eqref{eq:average} holds for at least one of the $v_i$.
\end{proof}

\paragraph{The step size.}
Finally, we show that some $\delta=1/\poly(n,d)$ suffices. Let $Y:=\alpha G^{1/2}A_vG^{1/2}$. By~\eqref{eq:gap} and~\eqref{eq:motion}, we have
$Z(t)=Z^{1/2}(I-tY+16p\,t^2Y^2)Z^{1/2}$. As $\norm{A_i}\le1/\sqrt n$ and $\norm v=1$, we have $\norm{A_v}\le1$, and so
$\norm Y\le\norm G\le\tr G\le2d$. As $0<(1-s+16ps^2)^{-1}\le1+s$ for $|s|\le1/2$, this gives that $Z(t)\succ0$ and $G(t)\preceq G+t\dot G$
for $t\le1/(4d)$. As $\tr\dot G=0$, $\tr G$ does not increase.

So the first three derivatives of $S$ are bounded by $\poly(n,d)$ during the step. As $\norm{S^{-1}}^p\le\Phi\le n$, for $\delta$ small enough we
have $S(t)\succeq(1-1/p)S$. So $\Phi(t)\le4\Phi$, and the first three derivatives of $\Phi$ are also bounded by $\poly(n,d)$. As $S\preceq10I$
and $p=O(\log(2+d/n))$, initially $\ddot\Phi\le-(p/n)\tr W\le-(p/n)10^{-p-1}\le-1/\poly(n,d)$. So $\ddot\Phi$ stays negative during the step,
and as $\dot\Phi=0$, $\Phi$ does not increase.

There are at most $n/\delta^2$ steps of length $\delta$, as each increases $\norm x^2$ by $\delta^2$, and at most $n$ shorter steps, as each
freezes a coordinate. So the algorithm runs in polynomial time, which proves Proposition~\ref{prop:partial}.

\end{document}